\documentclass[%
 reprint,
superscriptaddress,
 amsmath,amssymb,
 aps,
prb,
floatfix,
]{revtex4-2}
\usepackage[colorlinks=true, linkcolor=blue, citecolor=blue, urlcolor=blue]{hyperref}
\usepackage{graphicx}
\usepackage{dcolumn}
\usepackage{bm}
\usepackage[section]{placeins}

\begin{document}


\title{Dielectric Screening and Nonlocal Recombination in High-Harmonic Generation from Silicon Nanoclusters}

\author{Siyuan Li}
\email{li-siyuan@g.ecc.u-tokyo.ac.jp}
\affiliation{%
 Department of Nuclear Engineering and Management, Graduate School of Engineering, The University of Tokyo, 7-3-1 Hongo, Bunkyo-ku, Tokyo 113-8656, Japan
}

\author{Arqum Hashmi}
\affiliation{%
 Department of Nuclear Engineering and Management, Graduate School of Engineering, The University of Tokyo, 7-3-1 Hongo, Bunkyo-ku, Tokyo 113-8656, Japan
}

\author{Kazuhiro Yabana}
\affiliation{%
 Center for Computational Sciences, University of Tsukuba, Tsukuba 305-8577, Japan
}
\affiliation{%
 Department of Nuclear Engineering and Management, Graduate School of Engineering, The University of Tokyo, 7-3-1 Hongo, Bunkyo-ku, Tokyo 113-8656, Japan
}

\author{Mitsuharu Uemoto}
\affiliation{%
 Department of Electrical and Electronic Engineering, Graduate School of Engineering, Kobe University, Nada, Kobe 657-8501, Japan
}

\author{Shunsuke Yamada}
\affiliation{%
 Kansai Institute for Photon Science, National Institutes for Quantum Science and Technology (QST), 8-1-7 Umemidai, Kizugawa, Kyoto 619-0215, Japan
}

\author{Tomohito Otobe}
\affiliation{%
 Kansai Institute for Photon Science, National Institutes for Quantum Science and Technology (QST), 8-1-7 Umemidai, Kizugawa, Kyoto 619-0215, Japan
}

\author{Anatoli Kheifets}
\affiliation{%
 Research School of Physics, Australian National University, Canberra ACT 2601, Australia
}

\author{Kenichi L. Ishikawa\thanks{Corresponding author: \email{ishiken@n.t.u-tokyo.ac.jp}}}
\email{ishiken@n.t.u-tokyo.ac.jp}
\affiliation{%
 Department of Nuclear Engineering and Management, Graduate School of Engineering, The University of Tokyo, 7-3-1 Hongo, Bunkyo-ku, Tokyo 113-8656, Japan
}
\affiliation{%
 Photon Science Center, Graduate School of Engineering, The University of Tokyo, 7-3-1 Hongo, Bunkyo-ku, Tokyo 113-8656, Japan
}
\affiliation{%
 Research Institute for Photon Science and Laser Technology, The University of Tokyo, 7-3-1 Hongo, Bunkyo-ku, Tokyo 113-0033, Japan
}
\affiliation{%
Institute for Attosecond Laser Facility, The University of Tokyo, 7-3-1 Hongo, Bunkyo-ku, Tokyo 113-0033, Japan
}

\date{\today}

\begin{abstract}
High-harmonic generation (HHG) from nanoclusters lies between the local recollision physics of atoms and molecules and the electron--hole dynamics of extended solids. In this intermediate regime, physical surfaces and collective polarization can reshape strong-field electron motion, but their microscopic role remains unclear. Here we use real-time time-dependent density-functional theory to study HHG from hydrogen-passivated silicon nanoclusters. We find that the harmonic cutoff extends beyond the prediction of the conventional on-site three-step model. By separating the time-dependent Hartree and exchange--correlation contributions, we show that the time-dependent Hartree field generated by dielectric polarization accounts for most of the spectral difference between frozen and self-consistent propagation. This field forms a self-consistent near-field environment that reduces the laser-driven current relative to the frozen-Hamiltonian approximation and modifies the recollision dynamics. We further develop a spatially nonlocal classical trajectory model that predicts the cutoff trends over different cluster sizes, wavelengths, and intensities. These results identify dielectric nanoclusters as an intermediate strong-field regime between molecular and solid-state HHG.
\end{abstract}

\maketitle


\section{Introduction}

High-harmonic generation (HHG) converts intense low-frequency laser fields into coherent extreme-ultraviolet radiation and provides a sensitive probe of subcycle electronic motion \citep{KrauszIvanov2009}. In atoms and small molecules, the essential cutoff physics is captured by the three-step model, in which an electron is ionized, accelerated by the laser field, and driven back to recombine with its parent ion. This picture gives the well-known cutoff energy
\begin{equation}
E_{\mathrm{cut}} = I_p + 3.17 U_p,
\end{equation}
where $I_p$ is the ionization potential and $U_p$ is the ponderomotive energy \citep{Corkum1993,Lewenstein1994}. We denote the corresponding cutoff harmonic order by $H_{\mathrm{3step}}=E_{\mathrm{cut}}/\hbar\omega$, where $\hbar$ is the reduced Planck constant and $\omega$ is the driving angular frequency. More generally, dynamical electron--electron interactions beyond the single-active-electron picture can strongly modify HHG spectra in multielectron systems \citep{Tikhomirov2017PRL}. In crystalline solids, strong-field electron dynamics is instead commonly described by a momentum-space trajectory picture involving interband tunneling, laser-driven intraband acceleration, and electron--hole recombination across a periodic band structure \citep{Ghimire2011,Vampa2015,TancogneDejean2017PRL,TancogneDejean2017NC,Ikemachi2017}. This framework successfully explains characteristic features of solid-state HHG, including the approximately linear scaling of the cutoff with field strength, the emergence of multiple plateaus, and the sensitivity of the spectrum to electronic band structure and field polarization \citep{GhimireReis2019}.

Nanoclusters occupy an intermediate regime between small molecules and bulk solids. They retain discrete electronic levels and physical boundaries while also supporting collective polarization and dielectric screening. Previous strong-field and attosecond studies at the nanoscale have shown that surfaces, nanostructure geometry, and spatially varying local fields can substantially reshape electron motion and harmonic emission \citep{Ciappina2012PRA,Ciappina2017RPP,VampaPlasmon2017}. Screening and local-field effects are intrinsic to finite electronic systems \citep{ZangwillSoven1980} and have been shown to modify HHG from metal clusters \citep{NobusadaYabana2004}. Experiments on dielectric nanospheres have further demonstrated that finite-body polarization fields can control electron emission on subcycle time scales \citep{Zherebtsov2011NatPhys}.

HHG in finite and confined systems has been investigated in semiconductor quantum dots, rare-gas clusters, and cluster molecules with rotational periodicity \citep{Donnelly1996,Kundu2007,Park2014PRL,Nakagawa2022NatPhys,Gopalakrishna2023PRResearch,Peng2023SciAdv}. These studies have established that finite size, quantum confinement, collective electron motion, and local-field enhancement can strongly affect carrier acceleration and harmonic emission. In one-dimensional chains, Hansen et al.~\cite{Hansen2018PRA} relate the size-dependent cutoff to the distance available for electron--hole propagation. What remains unclear is how the self-consistent electronic response generates dielectric screening and affects HHG in a three-dimensional covalent nanocluster. It is also unresolved how finite-size effects enter the real-space trajectory picture that determines the HHG cutoff.

Hydrogen-passivated silicon nanoclusters provide a suitable platform for addressing these questions, since their electronic and optical properties evolve systematically with size from molecular-like confinement toward bulk silicon \citep{RohlfingLouie1998,Puzder2002,Li2016,Madden2024}. Since the driving wavelength is much larger than the cluster size, the cluster can develop a quasistatic polarization response characteristic of a finite dielectric body \citep{BohrenHuffman1983}. At the same time, the laser-driven electron excursion length under mid-infrared fields can be comparable to the cluster diameter. This motivates considering nonlocal recombination, in which an electron recombines at a position different from its emission site. Related nonlocal recombination mechanisms have been discussed in two-center molecular HHG \citep{Lein2005PRA} and in liquids \citep{Luu2018}, where the ellipticity dependence of the second plateau supports recombination at neighboring sites \citep{Mondal2026}, but their relevance to covalent semiconductor nanoclusters remains open.

In the present study, we investigate the microscopic origin of self-consistent dielectric screening in hydrogen-passivated silicon nanoclusters and its influence on HHG. To this end, we employ real-time propagation within time-dependent density-functional theory (TDDFT), a first-principles framework widely used for the optical response of molecules, clusters, and nanocrystals \citep{YabanaBertsch1999,YabanaAg1999,Chelikowsky2003}, as well as for strong-field dynamics in extended solids \citep{Noda2019,Li2026PRB,Otobe2012JAP}, including self-consistent screening in crystalline silicon \citep{Yabana2012PRB}. We first characterize the linear optical response and show that the driving frequencies lie well below the main electronic resonances, supporting an effective low-frequency dielectric description. By separating the Hartree and exchange--correlation contributions to the time-dependent Kohn--Sham potential, we identify the induced Hartree field as the dominant origin of the self-consistent screening. We then develop a real-space trajectory model in which the recombination position is allowed to vary across the cluster. The model captures the TDDFT cutoff trends over different cluster sizes, laser intensities, and driving wavelengths, supporting a finite-size interpretation of HHG in dielectric nanostructures.

This paper is organized as follows. Section~\ref{TDDFT} introduces the TDDFT framework and the evaluation of the HHG spectrum. Section~\ref{GSLR} presents the ground-state and linear-response properties of the size-dependent nanoclusters. Section~\ref{discussion} reports and analyzes the strong-field results, and Sec.~\ref{conclusions} summarizes our conclusions.

\section{Time-Dependent Density-Functional Theory}
\label{TDDFT}

Within time-dependent density-functional theory~\cite{RungeGross1984}, the quantum dynamics of the laser-driven many-electron system is obtained by propagating the time-dependent Kohn--Sham (TDKS) orbitals \(\psi_p(\mathbf r,t)\), where \(p\) labels the occupied Kohn--Sham orbitals. These orbitals satisfy the TDKS equation,
\begin{equation}
\label{eq:TDKS}
\begin{aligned}
i\hbar \frac{\partial}{\partial t}\psi_p(\mathbf r,t)
=&
\left[
\frac{1}{2m_{\mathrm e}}
\left(
-i\hbar\nabla
+\frac{e}{c}\mathbf A(t)
\right)^2
+ V_{\mathrm H}(\mathbf r,t)
\right. \\
&\left.
+ \hat V_{\mathrm{ion}}[\mathbf A(t)]
+ V_{\mathrm{xc}}
\right]
\psi_p(\mathbf r,t),
\end{aligned}
\end{equation}
where $m_{\mathrm e}$ is the electron mass, $e$ is the positive elementary charge, and $c$ is the speed of light. The electron--ion pseudopotential operator $\hat V_{\mathrm{ion}}[\mathbf A(t)]$ includes local and nonlocal terms~\cite{kleinman1982efficacious,fuchs1999ab}; its nonlocal term couples to the vector potential $\mathbf A(t)$ in the velocity gauge. The exchange--correlation potential $V_{\mathrm{xc}}$ is treated in the adiabatic local-density approximation (LDA) using the Perdew--Zunger parametrization~\cite{PerdewZunger1981}. For the near-nanometer-scale silicon clusters studied here, the cluster diameter is much smaller than the laser wavelength. We therefore use the dipole approximation in the transverse-field (velocity-gauge) form, where the spatially uniform vector potential $\mathbf A(t)$ is related to the applied laser electric field $\mathbf E_{\mathrm{ext}}(t)$ by $\mathbf E_{\mathrm{ext}}(t)=-(1/c)d\mathbf A(t)/dt$.
The time-dependent Hartree potential energy is
\begin{equation}
V_{\mathrm H}(\mathbf r,t)
=
e^2 \int
\frac{\rho(\mathbf r',t)}
{|\mathbf r-\mathbf r'|}
\,d\mathbf r',
\end{equation}
where the electron density is obtained from the propagated Kohn--Sham orbitals as
\begin{equation}
\label{eq:electron density}
\rho(\mathbf r,t)
=
2\sum_{p\in\mathrm{occ}} |\psi_p(\mathbf r,t)|^2 .
\end{equation}
The time dependence of $V_{\mathrm H}$ represents the self-consistent electrostatic response of the electron density. Since $V_{\mathrm H}$ is the potential energy of an electron in the Kohn--Sham Hamiltonian, the corresponding Hartree electric field is obtained as
\begin{equation}
\mathbf E_{\mathrm H}(\mathbf r,t)
=
\frac{1}{e}\nabla V_{\mathrm H}(\mathbf r,t),
\end{equation}
and we focus on the induced Hartree field,
\begin{equation}
\Delta \mathbf E_{\mathrm H}(\mathbf r,t)
=
\mathbf E_{\mathrm H}(\mathbf r,t)
-
\mathbf E_{\mathrm H}(\mathbf r,0),
\end{equation}
which represents the field generated by the laser-induced change in the electron density.

To separate the role of the self-consistent Hartree response, we also perform frozen-Hamiltonian real-time calculations. In this approximation, the Hartree and exchange--correlation potentials remain fixed at their ground-state values while the external laser field retains its time dependence.

The linear optical response is evaluated from the induced dipole moment. The electronic dipole moment is calculated as
\begin{equation}
\mathbf D_e(t)
=
-e\int \mathbf r\,\rho(\mathbf r,t)\,d\mathbf r .
\end{equation}
The induced dipole moment is defined by subtracting its ground-state value,
\begin{equation}
\Delta \mathbf D(t)
=
\mathbf D_e(t)-\mathbf D_e(0).
\end{equation}

For an isolated cluster, the volume-integrated electron-number current is
\begin{equation}
\mathbf I_{\mathrm N}(t)
=2\sum_{p\in\mathrm{occ}}
\operatorname{Re}\langle\psi_p(t)|\hat{\mathbf v}(t)|\psi_p(t)\rangle .
\label{eq:current_density}
\end{equation}
Here $\hat{\mathbf v}(t)$ includes the nonlocal pseudopotential contribution, and the factor of two accounts for spin degeneracy. The charge current is $-e\mathbf I_{\mathrm N}$.
We report all HHG spectra per cluster using the $z$ component of the total electron-number current:
\begin{equation}
S_{\mathrm N}(\omega)
=
\left|
\int dt\,
w(t)
I_{\mathrm N,z}(t)
e^{i\omega t}
\right|^2 .
\label{eq:current_spectrum}
\end{equation}
We apply the built-in smooth temporal window,
\begin{equation}
w(t)
=
1
-3\left(\frac{t}{T}\right)^2
+2\left(\frac{t}{T}\right)^3 ,
\label{eq:smooth_window}
\end{equation}
with \(T\) being the total propagation time. This window is introduced to suppress finite-time artifacts in the Fourier transform.

Using the open-source real-time TDDFT package SALMON~\cite{Noda2019}, we simulate silicon nanoclusters in a large real-space simulation box. To suppress artificial reflections from the simulation boundary, the production calculations use a complex absorbing potential. Details of the structure optimization, simulation box, real-space grid, and absorbing boundary are provided in Appendix~\ref{app:numerical_setup}.

\section{Ground State and Linear Response}
\label{GSLR}
Hydrogen-passivated quasi-spherical silicon nanoclusters with different sizes are considered in this work. The structural and electronic properties, including the highest occupied molecular orbital (HOMO)--lowest unoccupied molecular orbital (LUMO) gap, are summarized in Table~\ref{tab:si_cluster_parameters}. The silicon framework is constructed by extracting all atoms within a prescribed radius from crystalline silicon, followed by hydrogen passivation of the surface dangling bonds.

\begin{table*}[tbp]
\centering
\caption{Electronic, size, and dielectric parameters of the hydrogen-passivated silicon clusters used in this work. The ionization potential is estimated as $I_p \simeq -\varepsilon_{\rm HOMO}$ from isolated-cluster ground-state calculations, where $\varepsilon_{\rm HOMO}$ is the HOMO Kohn--Sham eigenvalue. The geometric radius $R$ is the maximum distance of any nucleus from the arithmetic mean of all nuclear positions, while $R_{\mathrm s}$ is the effective sphere radius defined from a fixed ground-state electron-density isosurface. $\bar\alpha_{zz}=\mathrm{Re}\,\alpha_{zz}(\omega_{\mathrm{ref}})/(4\pi\varepsilon_0)$ is the polarizability volume at $\hbar\omega_{\mathrm{ref}}=0.775$~eV.}
\label{tab:si_cluster_parameters}
\begin{tabular}{lcccccc}
\hline
System & HOMO--LUMO gap (eV) & $I_p$ (eV) & $R$ (nm) & $R_{\mathrm s}$ (nm) & $\bar\alpha_{zz}$ (\AA$^3$) & $\varepsilon_{\mathrm s}$ \\
\hline
SiH$_4$            & 8.324 & 8.539 & 0.149 & 0.220 & 5.072 & 3.729 \\
Si$_{10}$H$_{16}$ & 4.633 & 6.895 & 0.383 & 0.416 & 47.855 & 6.948 \\
Si$_{29}$H$_{36}$ & 3.526 & 6.373 & 0.578 & 0.580 & 129.682 & 6.946 \\
Si$_{59}$H$_{60}$ & 2.907 & 6.062 & 0.803 & 0.722 & 265.954 & 8.226 \\
\hline
\end{tabular}
\end{table*}

\begin{figure}[t]
\centering
\includegraphics[width=\linewidth]{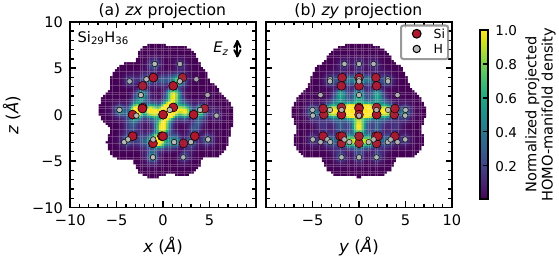}
\caption{
Structure and projected HOMO-manifold density of Si$_{29}$H$_{36}$.
Panels (a) and (b) show the density projected onto the $zx$ and $zy$ planes, respectively, by integrating along the direction perpendicular to each plane.
We sum the densities of the three nearly degenerate highest occupied orbitals. Red and gray spheres denote Si and H atoms, respectively; the arrow indicates the laser-polarization direction.
}
\label{fig:homo_manifold}
\end{figure}

Figure~\ref{fig:homo_manifold} shows the real-space density of the HOMO manifold of Si$_{29}$H$_{36}$, obtained by summing the densities of the three nearly degenerate highest occupied Kohn--Sham orbitals. The HOMO manifold is delocalized across the nanocluster, including along the laser-polarization direction.

As the cluster size increases, both the HOMO--LUMO gap and the ionization potential ($I_{\rm p}$) decrease systematically, indicating a gradual evolution from molecule-like electronic structures toward the bulk silicon limit. This trend is consistent with the increasing electronic delocalization and the reduction of quantum confinement in larger nanoclusters. The geometric radii of the three nanoclusters range from 0.383 to 0.803~nm.

Because the cutoff estimates depend explicitly on \(I_{\rm p}\), we checked the Koopmans-like estimate \(I_{\rm p}\simeq -\varepsilon_{\rm HOMO}\), where \(\varepsilon_{\rm HOMO}\) is the highest occupied Kohn--Sham eigenvalue \citep{Mauger2019StructDyn}, against the electron-escape threshold obtained from a weak-field linear-response photoionization calculation. As shown in Appendix~\ref{app:numerical_setup} and Fig.~\ref{fig:ip_check}, the Si$_{10}$H$_{16}$ escape onset lies near its $-\varepsilon_{\rm HOMO}$.

For the dielectric-sphere and classical trajectory models, we define the effective sphere radius \(R_{\mathrm s}\) from the volume enclosed by a fixed ground-state electron-density isosurface,
\begin{equation}
V_{\rho}
=
\int
\Theta\!\left[\rho_0(\mathbf r)-\rho_{\mathrm{cut}}\right]
\,d\mathbf r,
\qquad
R_{\mathrm s}
=
\left(
\frac{3V_{\rho}}{4\pi}
\right)^{1/3}.
\end{equation}
Here $\Theta$ is the Heaviside step function and $\rho_0$ is the ground-state electron density. For Si$_{29}$H$_{36}$, a fit to the three-dimensional distribution of the induced Hartree field component $\Delta E_{\mathrm H,z}$ gives an effective radius of 0.583~nm (Appendix~\ref{app:dielectric_sphere}). We use $R_{\mathrm s}=0.580$~nm as the reference radius, for which the isosurface threshold is
\begin{equation}
\rho_{\mathrm{cut}}
=
1.89\times10^{-2}~\mathrm{electrons}/\text{\AA}^{3}.
\end{equation}
The same threshold is then applied to all systems without further size-dependent adjustment, yielding the \(R_{\mathrm s}\) values listed in Table~\ref{tab:si_cluster_parameters}.

The linear optical response of isolated silicon nanoclusters is calculated using the real-time delta-kick method~\cite{YabanaBertsch1996,YabanaBertsch1999,Bertsch2000PRB}. A weak impulsive momentum kick, corresponding to a momentum shift \(\hbar\kappa_\mu\), is applied along a Cartesian direction \(\mu\) (\(\mu=x,y,z\)), after which the resulting orbitals are propagated with the field-free time-dependent Kohn--Sham equation. The frequency-dependent polarizability tensor is obtained from the Fourier transform of the induced dipole moment,
\begin{equation}
\alpha_{\nu\mu}(\omega)
=
-\frac{e}{\hbar\kappa_\mu}
\int_0^T
\Delta D_\nu(t)
\,w(t)\,
e^{i\omega t}\,dt .
\end{equation}
Here \(\mu\) denotes the direction of the impulsive perturbation, whereas \(\nu\) denotes the direction of the induced dipole response.
The distribution of the oscillator strength \(f_\mu\) corresponding to the diagonal response is calculated as
\begin{equation}
\frac{df_\mu}{dE}
=
\frac{2m_{\mathrm e}\omega}{\pi\hbar e^2}
\operatorname{Im}\alpha_{\mu\mu}(\omega),
\end{equation}
with \(E=\hbar\omega\).

\begin{figure}[t]
\centering
\includegraphics[width=0.95\linewidth]{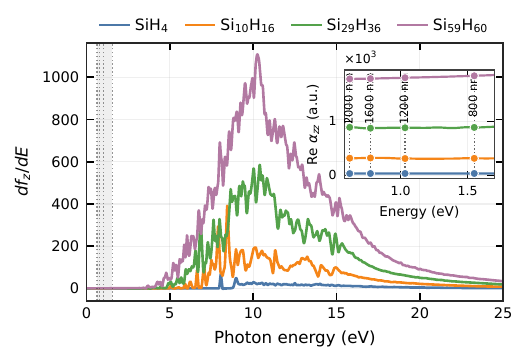}
\caption{
Linear optical response of hydrogen-passivated silicon nanoclusters.
The main panel shows the optical strength function $df_z/dE$ in atomic units (a.u.) as a function of excitation energy.
The shaded region marks the driving photon-energy range used in the strong-field HHG simulations, 0.62--1.55~eV, corresponding to wavelengths of 800--2000~nm.
The inset shows the real part of the frequency-dependent polarizability, $\mathrm{Re}\,\alpha_{zz}(\omega)$ (a.u.), in the same low-energy range.
}
\label{fig:linear_response}
\end{figure}

Figure~\ref{fig:linear_response} shows the calculated optical strength function for a perturbation polarized along the $z$ direction. The clusters exhibit pronounced optical resonances near $10$~eV, whereas the driving photon energies used in the strong-field calculations, 0.62--1.55~eV (800--2000~nm), are far below these resonances.

The inset of Fig.~\ref{fig:linear_response} shows that $\mathrm{Re}\,\alpha_{zz}$ increases with cluster size but varies only weakly over the driving range. We therefore calibrate the sphere at a single reference photon energy, $\hbar\omega_{\mathrm{ref}}=0.775$~eV. With $R_{\mathrm s}$ fixed by the density criterion, the electrostatic polarizability of a sphere in vacuum gives
\begin{equation}
\frac{\mathrm{Re}\,\alpha_{zz}(\omega_{\mathrm{ref}})}
{4\pi\varepsilon_0R_{\mathrm s}^3}
=\frac{\varepsilon_{\mathrm s}-1}{\varepsilon_{\mathrm s}+2}.
\label{eq:lr_calibration}
\end{equation}
Dividing the SI polarizability by $4\pi\varepsilon_0$ gives the polarizability volume. Table~\ref{tab:si_cluster_parameters} lists the resulting effective parameters, including SiH$_4$ as a molecular reference. We keep each pair $(R_{\mathrm s},\varepsilon_{\mathrm s})$ fixed across driving wavelengths and intensities.

\section{Results and Discussion}
\label{discussion}  
\begin{figure}[t]
\centering
\includegraphics[width=0.95\linewidth]{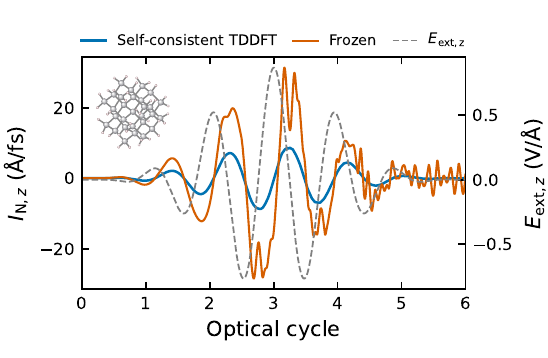}
\caption{
Laser-driven current response of Si$_{29}$H$_{36}$.
The $z$ component of the total electron-number current, $I_{\mathrm N,z}(t)$, is shown for the fully self-consistent TDDFT calculation and the frozen-Hamiltonian propagation.
The gray dashed curve denotes the external field $E_{\mathrm{ext},z}(t)$, plotted on the right axis. The inset shows the optimized Si$_{29}$H$_{36}$ structure.
}
\label{fig:current}
\end{figure}

We first examine the laser-driven current response of Si$_{29}$H$_{36}$. The applied field is linearly polarized along the $z$ direction, with photon energy $\hbar\omega=0.775~\mathrm{eV}$ (central wavelength $1600~\mathrm{nm}$), peak intensity $1.0\times10^{13}~\mathrm{W/cm^2}$, and envelope length parameter $\tau=32.04~\mathrm{fs}$. The intensity-envelope full width at half maximum (FWHM) is approximately $8.49~\mathrm{fs}$. The $z$ component of the vector potential has a $\cos^4$ envelope,
\begin{equation}
A_z(t)
=
-\frac{cF}{\omega}
\cos^4\!\left[
\frac{\pi(t-\tau/2)}{\tau}
\right]
\sin\!\left[
\omega(t-\tau/2)
\right],
\label{eq:laser_vector_potential}
\end{equation}
for $0\le t\le\tau$, and $A_z(t)=0$ otherwise. Here $F$ is the peak electric-field amplitude, and the driving field is $E_{\mathrm{ext}}(t)=-(1/c)dA_z(t)/dt$. Figure~\ref{fig:current} compares the total electron-number currents obtained from fully self-consistent TDDFT and frozen-Hamiltonian propagations. The frozen-Hamiltonian calculation produces a much larger current response; quantitatively, the root-mean-square (RMS) current in the fully self-consistent calculation is 0.335 times that in the frozen-Hamiltonian calculation over the same pulse. In addition, the fundamental component of the electron-number current approximately lags the external electric field by $\pi/2$, consistent with a predominantly reactive off-resonant polarization response.

\begin{figure}[t]
\centering
\includegraphics[width=0.95\linewidth]{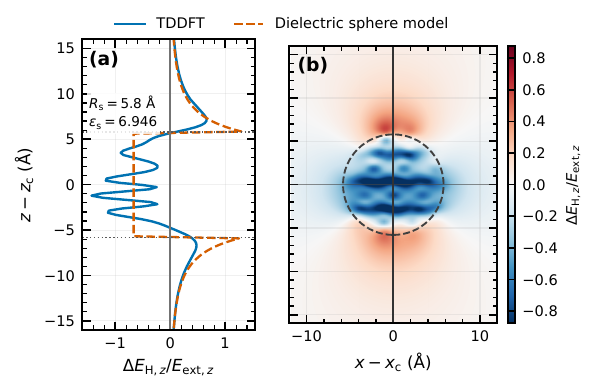}
\caption{
Induced Hartree electric field of Si$_{29}$H$_{36}$ at $t=16.00$~fs.
Panel (a) compares the TDDFT field along the central $z$ axis with the dielectric sphere model, using $R_{\mathrm s}=0.580$~nm and $\varepsilon_{\mathrm s}=6.946$. Panel (b) shows $\Delta E_{\mathrm H,z}/E_{\mathrm{ext},z}$ in the $zx$ plane, averaged over $|y-y_{\mathrm c}|\le R_{\mathrm s}$. The dashed circle marks the sphere boundary.
}
\label{fig:hartree_field}
\end{figure}

To elucidate the microscopic origin of the difference between the self-consistent and frozen-Hamiltonian currents in Fig.~\ref{fig:current}, we examine the $z$ component of the induced Hartree electric field, $\Delta E_{\mathrm H,z}$. As a representative example, we show the field distribution at the time $t=16.00~\mathrm{fs}$, near the pulse peak ($t_\mathrm{peak}=16.02~\mathrm{fs}$). Figure~\ref{fig:hartree_field}(b) shows its spatial distribution projected onto the $zx$ plane, while Fig.~\ref{fig:hartree_field}(a) presents the corresponding line profile along the central $z$ axis, defined by $x=x_{\mathrm c}$ and $y=y_{\mathrm c}$, where $\mathbf r_{\mathrm c}=(x_{\mathrm c},y_{\mathrm c},z_{\mathrm c})$ denotes the cluster center. A pronounced dipolar field pattern emerges. Averaged over the cluster interior, the induced field consistently points opposite to the external laser field, indicating efficient dielectric screening. The oscillations in the line profile arise from the microscopic atomic structure and nearby ionic cores along the slice. Outside the cluster, however, the induced field changes sign and becomes locally enhanced near the two poles of the cluster.

Since the laser wavelength is much larger than the cluster diameter, the external field is effectively uniform across the entire nanocluster. The induced Hartree field therefore closely resembles the electrostatic response of an ideal dielectric sphere, whose internal field is spatially uniform while the external field exhibits the characteristic dipolar enhancement that decays as $1/r^3$. Writing $\mathbf u=\mathbf r-\mathbf r_{\mathrm c}$ and $u_z=z-z_{\mathrm c}$, we model the induced Hartree potential-energy correction as

\begin{equation}
\Delta V_{\mathrm H}^{\mathrm{model}}(\mathbf r,t)
=
-e\beta E_{\mathrm{ext}}(t)
\begin{cases}
u_z, & |\mathbf u| \le R_{\mathrm s}, \\[6pt]
\dfrac{R_{\mathrm s}^{3}u_z}
{|\mathbf u|^{3}},
& |\mathbf u| > R_{\mathrm s},
\end{cases}
\label{eq:hartree_energy}
\end{equation}
Here $\varepsilon_{\mathrm s}$ is the effective dielectric constant. The dimensionless parameter $\beta$, defined by

\begin{equation}
\beta
=
\frac{\varepsilon_{\mathrm s}-1}
{\varepsilon_{\mathrm s}+2},
\label{eq:beta}
\end{equation}
characterizes the strength of the induced polarization field.

The corresponding induced field is obtained as
\begin{equation}
\Delta \mathbf E_{\mathrm H}^{\mathrm{model}}(\mathbf r,t)
=
\frac{1}{e}
\nabla
\Delta V_{\mathrm H}^{\mathrm{model}}(\mathbf r,t).
\label{eq:hartree_field_model}
\end{equation}
Fitting the three-dimensional distribution of $\Delta E_{\mathrm H,z}$ gives $\varepsilon_{\mathrm s}=7.13$, close to the value of 6.946 obtained from the low-frequency polarizability at $R_{\mathrm s}=0.580$~nm. With the polarizability-based value, the ratio of the total internal field to the applied field is $1-\beta=3/(\varepsilon_{\mathrm s}+2)=0.3353$. This is close to the ratio of the fully self-consistent to frozen-Hamiltonian RMS currents (0.335, Fig.~\ref{fig:current}), consistent with dielectric screening of the laser-driven current.
At $t=16.00~\mathrm{fs}$, the dielectric-sphere model reproduces the axial profile of the induced Hartree field component $\Delta E_{\mathrm H,z}$ [Fig.~\ref{fig:hartree_field}(a)].

\begin{figure}[t]
\centering
\includegraphics[width=0.95\linewidth]{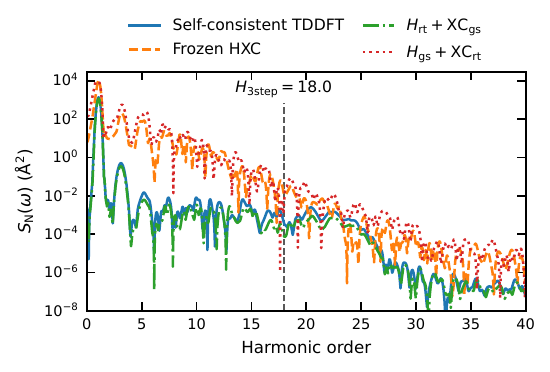}
\caption{
High-harmonic spectra of Si$_{29}$H$_{36}$ for four treatments of the Hartree and XC potentials:
fully self-consistent TDDFT (blue solid), frozen HXC (orange dashed),
$H_{\mathrm{rt}}+XC_{\mathrm{gs}}$ (green dash-dotted), and
$H_{\mathrm{gs}}+XC_{\mathrm{rt}}$ (red dotted).
The vertical dashed line marks the conventional three-step cutoff, $H_{\mathrm{3step}}=18.0$.
}
\label{fig:hartree_xc}
\end{figure}

Figure~\ref{fig:hartree_xc} compares HHG spectra obtained with different treatments of the time-dependent Hartree and exchange--correlation (XC) potentials. Relative to the fully self-consistent TDDFT result (blue solid curve), the frozen-Hamiltonian spectrum (Frozen HXC, orange dashed curve) substantially overestimates plateau intensity. Updating the Hartree potential while keeping the XC potential frozen ($H_{\mathrm{rt}}+XC_{\mathrm{gs}}$, green dash-dotted curve) nearly reproduces the fully self-consistent TDDFT spectrum, whereas updating only the XC potential ($H_{\mathrm{gs}}+XC_{\mathrm{rt}}$, red dotted curve) leaves the spectrum nearly identical to the frozen-Hamiltonian result (orange dashed curve). These results identify the time-dependent Hartree response as the dominant contribution to the self-consistent shaping of the HHG spectral profile, while the time dependence of the XC potential plays only a minor role under the present laser conditions.

The fully self-consistent calculation exhibits the cutoff around the 22nd harmonic, beyond the conventional three-step prediction of $H_{\mathrm{3step}}=18.0$. In strong-field photoemission from silica nanospheres, dielectric near fields influence electron acceleration and surface rescattering \citep{Seiffert2016}. Here we examine how the induced field affects the maximum energy available at recombination.

We construct a classical trajectory model in which an electron is released from the cluster surface with zero initial velocity and subsequently accelerated by both the external laser field and the induced field obtained from the dielectric sphere model shown in Eq.~(\ref{eq:hartree_field_model}). The trajectory calculation uses the same time-dependent electric field $E_{\mathrm{ext}}(t)$ as in the TDDFT simulation. More specifically, restricting the motion to the laser-polarization axis and measuring \(z\) from the cluster center, we integrate the following Newton equation of motion,
%
\begin{equation}
m_{\mathrm e}\frac{d^2 z(t)}{dt^2}
=
-e\left[
E_{\mathrm{ext}}(t)
+
\Delta E_{\mathrm H,z}^{\mathrm{model}}(z,t)
\right],
\end{equation}
with the initial conditions
\begin{equation}
z(t_{\mathrm i})=z_{\mathrm i},
\qquad
\dot z(t_{\mathrm i})=0,
\end{equation}
where $t_{\mathrm i}$ is the ionization time and $z_{\mathrm i}=\pm R_{\mathrm s}$ is the electron release position on the effective cluster surface.
We retain only trajectories that first leave the surface and enter the vacuum. On their first inward crossing of the release surface, we follow them until they reverse direction, reach the opposite surface, or the pulse ends, whichever occurs first. For a target $z_{\mathrm r}$ reached during this inward passage, the recombination time $t_{\mathrm r}$ is the first time on that passage satisfying
\begin{equation}
z(t_{\mathrm r};t_{\mathrm i},z_{\mathrm i})=z_{\mathrm r}.
\label{eq:return_condition}
\end{equation}

The corresponding recollision kinetic energy is given by
\begin{equation}
K(t_{\mathrm i},z_{\mathrm i},t_{\mathrm r})
=
\frac{1}{2}m_{\mathrm e}
\dot z^2(t_{\mathrm r};t_{\mathrm i},z_{\mathrm i}).
\end{equation}
We then maximize this first-arrival kinetic energy over the ionization time, the two surface release positions, and the allowed recombination positions $z_{\mathrm r}\in[-R_{\mathrm s},R_{\mathrm s}]$,
\begin{equation}
K_{\max}
=
\max_{t_{\mathrm i},\,z_{\mathrm i},\,z_{\mathrm r}}
\left[
\frac{1}{2}m_{\mathrm e}
\dot z^2(t_{\mathrm r};t_{\mathrm i},z_{\mathrm i})
\right].
\label{eq:kmax}
\end{equation}
Finally, the predicted harmonic cutoff is given by
\begin{equation}
H_{\mathrm{cut}}
=
\frac{I_{\mathrm p}+K_{\max}}{\hbar\omega}.
\end{equation}
The on-site model fixes $z_{\mathrm r}=z_{\mathrm i}$, so recombination occurs at the first inward crossing of the release surface. The opposite-side model fixes $z_{\mathrm r}=-z_{\mathrm i}$, and the optimized model allows $z_{\mathrm r}$ to vary within the allowed interval $[-R_{\mathrm s},R_{\mathrm s}]$ in Eq.~(\ref{eq:kmax}). For later comparison, the corresponding trajectory-model cutoffs are denoted by $H_{\mathrm{onsite}}$, $H_{\mathrm{opp}}$, and $H_{\mathrm{opt}}$, respectively.

\begin{figure}[t]
\centering
\includegraphics[width=0.90\linewidth]{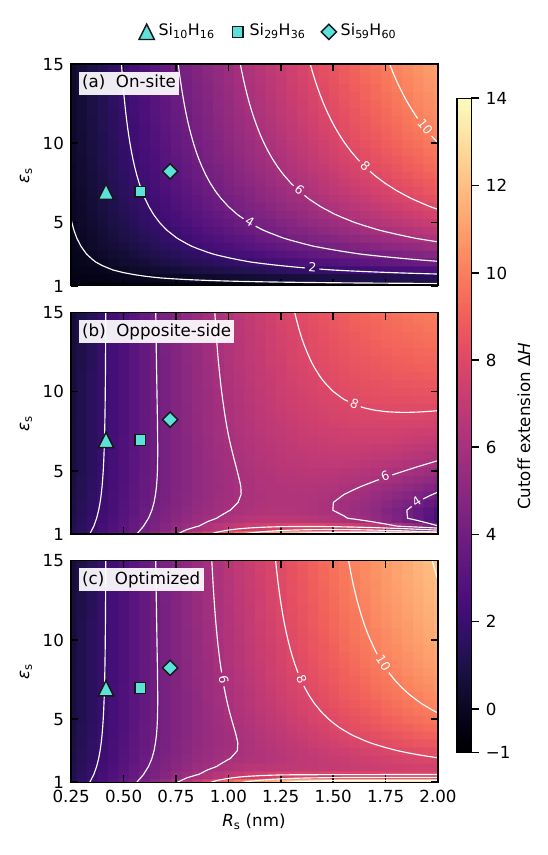}
\caption{
Finite-size and dielectric-response dependence of the classical trajectory cutoff.
The color maps show the additional cutoff order,
$\Delta H=(K_{\max}-3.17U_{\mathrm p})/\hbar\omega$,
as a function of the effective cluster radius $R_{\mathrm s}$ and dielectric constant $\varepsilon_{\mathrm s}$.
The three panels correspond to on-site recombination (a), opposite-side recombination (b), and optimized nonlocal recombination (c), respectively.
White contours indicate constant $\Delta H$. Symbols mark the $(R_{\mathrm s},\varepsilon_{\mathrm s})$ pairs for Si$_{10}$H$_{16}$, Si$_{29}$H$_{36}$, and Si$_{59}$H$_{60}$ from Table~\ref{tab:si_cluster_parameters}. The driving wavelength is 1600~nm and the peak intensity is $10^{13}$~W/cm$^2$.
}
\label{fig:trajectory_model}
\end{figure}

Figure~\ref{fig:trajectory_model}(a) shows how the induced field modifies the maximum energy for return to the emission site. In the range spanned by the three silicon nanoclusters, the on-site cutoff enhancement increases with both radius and dielectric constant. At the calibrated Si$_{29}$H$_{36}$ parameters the on-site cutoff is $H_{\mathrm{onsite}}=19.95$, compared with $H_{\mathrm{3step}}=18.00$. At $\varepsilon_{\mathrm s}=1$ the induced field vanishes and the finite-pulse on-site calculation approaches the conventional three-step estimate.

In a nanocluster, however, the electron may recombine at a position different from its emission site. When the cluster size becomes comparable to the electron excursion distance, such nonlocal recombination may have a significant effect.
To estimate the effect of nonlocal recombination, we first consider the limiting case in which the electron recombines at the opposite surface [Fig.~\ref{fig:trajectory_model}(b)]. Near the parameters of the three nanoclusters marked in the figure, the opposite-side cutoff enhancement increases with radius at fixed dielectric constant but is nearly independent of dielectric constant at fixed radius. This behavior suggests that, once the returning electron traverses the entire nanocluster, the additional energy gain is governed mainly by the extended propagation distance and is less sensitive to the precise strength of the polarization field. For Si$_{29}$H$_{36}$ at 1600~nm, the predicted cutoff increases from $H_{\mathrm{onsite}}=19.95$ to $H_{\mathrm{opp}}=21.38$. The opposite-side cutoff is in good agreement with the fully self-consistent TDDFT calculation, which gives a cutoff near the 22nd harmonic.

\begin{figure*}[t]
\centering
\includegraphics{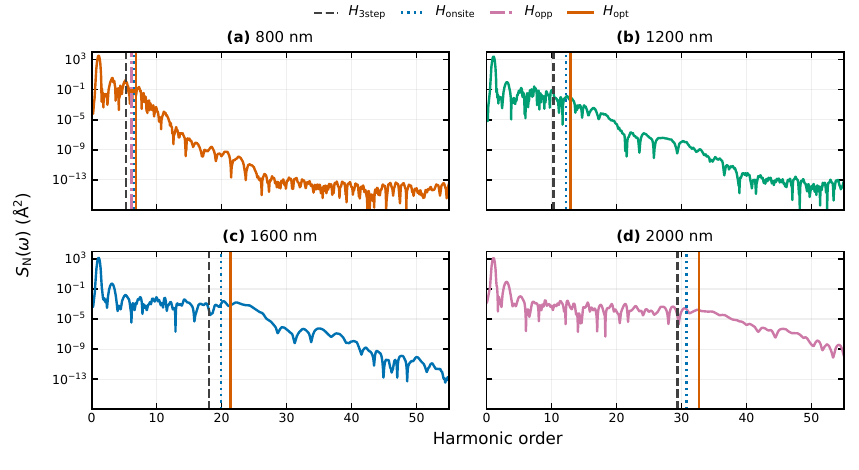}
\caption{
Wavelength dependence of the HHG cutoff in Si$_{29}$H$_{36}$ at a peak laser intensity of $1.0\times10^{13}~\mathrm{W/cm^2}$.
Panels (a)--(d) show TDDFT spectra calculated at driving wavelengths of 800, 1200, 1600, and 2000~nm, respectively.
The envelope length is scaled with wavelength to maintain approximately six optical cycles.
The vertical dashed, dotted, dash-dotted, and solid lines indicate $H_{\mathrm{3step}}$, $H_{\mathrm{onsite}}$, $H_{\mathrm{opp}}$, and $H_{\mathrm{opt}}$, respectively.
Table~\ref{tab:scan_cutoffs} lists the predicted cutoff orders and optimized recombination displacements.
}
\label{fig:wavelength_dependence}
\end{figure*}

We then allow the recombination position to vary continuously within the nanocluster and determine where the returning electron attains its maximum kinetic energy [Fig.~\ref{fig:trajectory_model}(c)]. For Si$_{29}$H$_{36}$ under the same conditions, the maximum occurs at the opposite surface, so $H_{\mathrm{opt}}=H_{\mathrm{opp}}$. For a larger cluster or a shorter driving wavelength, however, the electron excursion can be short relative to the cluster diameter, and the electron can reach its maximum kinetic energy before reaching the opposite surface. To examine this crossover as the wavelength varies, we characterize the excursion by the quiver amplitude,
\begin{equation}
x_{\mathrm q}
=
\frac{eF}{m_{\mathrm e}\omega^2},
\end{equation}
which scales linearly with the field amplitude and quadratically with the wavelength. Therefore, the driving wavelength and peak intensity provide control parameters for tuning the electron excursion relative to the cluster diameter and thereby shifting the recombination position that maximizes the kinetic energy. Figure~\ref{fig:wavelength_dependence} compares the TDDFT spectra of Si$_{29}$H$_{36}$ with the cutoff predictions at different driving wavelengths. The optimized nonlocal trajectory model reproduces the TDDFT cutoff trends over the wavelength range considered. At 800~nm, the optimized cutoff exceeds both the on-site and opposite-side estimates, with the maximum kinetic energy reached at an interior recombination position before the electron arrives at the opposite surface. As the wavelength increases, the electron excursion grows and the optimal recombination position shifts toward the opposite side of the cluster. At 1200~nm and longer wavelengths, the optimized cutoff becomes close to the opposite-side recombination limit. The agreement across these wavelengths supports the nonlocal trajectory picture for the cutoff extension.

\begin{figure*}[t]
\centering
\includegraphics{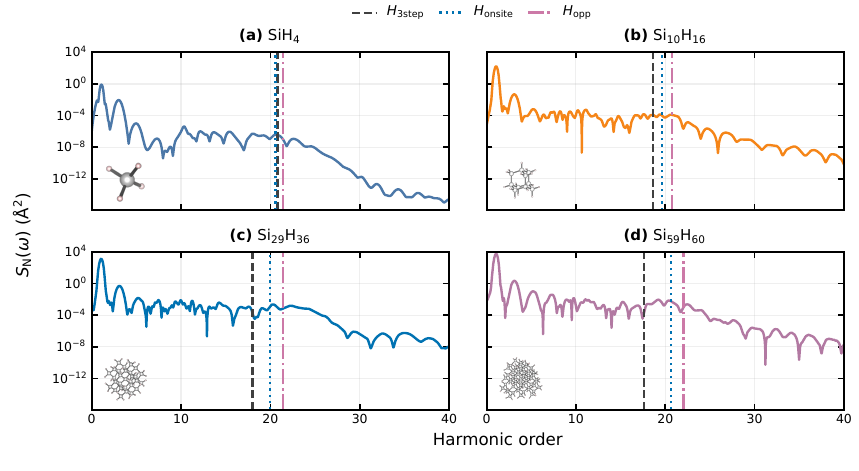}
\caption{
High-harmonic spectra of hydrogen-passivated silicon systems with different sizes.
At 1600~nm and $10^{13}~\mathrm{W/cm^2}$, panels (a)--(d) show the fully self-consistent TDDFT spectra for SiH$_4$, Si$_{10}$H$_{16}$, Si$_{29}$H$_{36}$, and Si$_{59}$H$_{60}$, respectively.
Radii and dielectric constants are taken from Table~\ref{tab:si_cluster_parameters}. Vertical dashed, dotted, and dash-dotted lines indicate $H_{\mathrm{3step}}$, $H_{\mathrm{onsite}}$, and $H_{\mathrm{opp}}$, respectively.
The corresponding values are listed in Table~\ref{tab:scan_cutoffs}.
}
\label{fig:hhg_size}
\end{figure*}

Figure~\ref{fig:hhg_size} compares the HHG spectra of silicon nanoclusters with different sizes together with $H_{\mathrm{3step}}$, $H_{\mathrm{onsite}}$, and $H_{\mathrm{opp}}$. The conventional model (vertical dashed line) systematically underestimates the cutoff for all clusters investigated. Including the induced dielectric field through on-site recombination partially improves the agreement but still predicts cutoff energies below the TDDFT results. In contrast, the opposite-side nonlocal model consistently reproduces the TDDFT cutoff over the entire size range considered. This comparison indicates that the self-consistent Hartree response generates the dielectric polarization field and controls the spectral response, while the cutoff scaling is quantitatively captured by spatially nonlocal recollision trajectories enabled by the finite cluster size.

To test the effect of the prescribed polarization field on the HHG spectrum, we introduce the model time-dependent Hartree potential-energy correction into the frozen-Hamiltonian calculation,
\begin{equation}
\hat H_{\mathrm{FH}+H_{\mathrm{model}}}(t)
=
\hat H_{\mathrm{FH}}(t)
+
\Delta V_{\mathrm H}^{\mathrm{model}}(\mathbf r,t),
\end{equation}
\begin{equation}
\begin{aligned}
\hat H_{\mathrm{FH}}(t)
=&\,
\frac{1}{2m_{\mathrm e}}
\left(
-i\hbar\nabla
+\frac{e}{c}\mathbf A(t)
\right)^2
+
\hat V_{\mathrm{ion}}[\mathbf A(t)]
\\
&+
V_{\mathrm H}(\mathbf r,0)
+
V_{\mathrm{xc}}(\mathbf r,0).
\end{aligned}
\end{equation}
Here $V_{\mathrm H}(\mathbf r,0)$ and $V_{\mathrm{xc}}(\mathbf r,0)$ are the ground-state Hartree and exchange--correlation potentials.

\begin{figure}[t]
\centering
\includegraphics[width=0.95\linewidth]{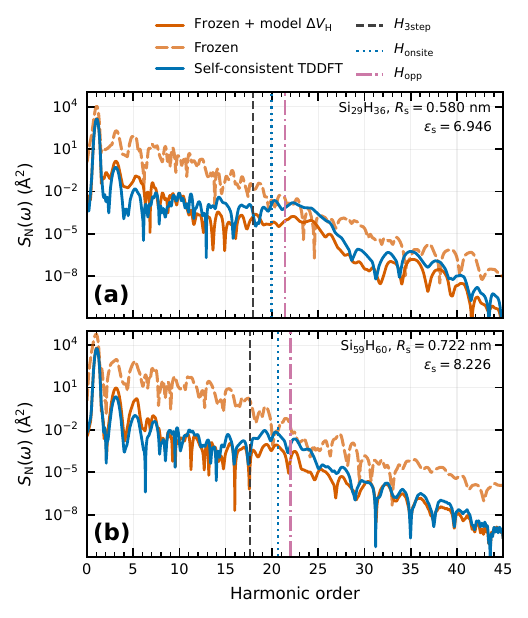}
\caption{
Validation of the model induced Hartree potential in the HHG spectra.
Panels (a) and (b) show the spectra of Si$_{29}$H$_{36}$ and Si$_{59}$H$_{60}$, respectively.
The blue solid curves are the fully self-consistent TDDFT reference results.
The orange dashed curves show the frozen-Hamiltonian spectra, while the orange solid curves are obtained from frozen-Hamiltonian propagations with the analytical model Hartree potential $\Delta V_{\mathrm H}^{\mathrm{model}}(\mathbf r,t)$ added explicitly.
The vertical dashed, dotted, and dash-dotted lines indicate $H_{\mathrm{3step}}$, $H_{\mathrm{onsite}}$, and $H_{\mathrm{opp}}$, respectively.
}
\label{fig:model_hhg}
\end{figure}

Figure~\ref{fig:model_hhg} compares the resulting HHG spectra with the fully self-consistent TDDFT and frozen-Hamiltonian calculations for Si$_{29}$H$_{36}$ and Si$_{59}$H$_{60}$. The frozen Hamiltonian substantially overestimates harmonic intensity and does not reproduce the TDDFT cutoff behavior, as we have already seen in Fig.~\ref{fig:hartree_xc}.
Once the model Hartree potential-energy correction is incorporated, the artificial-potential spectra closely reproduce both the harmonic intensity and the cutoff extension observed in the fully self-consistent TDDFT spectra. This comparison supports the interpretation that the principal role of the time-dependent Hartree potential in HHG under the present conditions is to generate the polarization field surrounding the nanocluster.

\let\originalFloatBarrier\FloatBarrier
\let\FloatBarrier\relax
\section{Conclusions}
\let\FloatBarrier\originalFloatBarrier
\label{conclusions}

We have investigated high-harmonic generation from hydrogen-passivated silicon nanoclusters using real-time TDDFT. We have found that the frozen-Hamiltonian propagation substantially overestimates the laser-driven current and does not reproduce the plateau-cutoff profile obtained from the self-consistent propagation. 
By selectively freezing either the Hartree or the exchange--correlation potential, we have identified the time-dependent Hartree response as the main source of the differences between the fully self-consistent and frozen-Hamiltonian HHG spectra.
The induced Hartree field screens the cluster interior and produces a dipolar near field, which is well reproduced by a dielectric-sphere model and the weakly dispersive linear response. Adding the model dielectric-sphere potential to frozen-Hamiltonian propagation recovers the main TDDFT spectral features.

The observed cutoff exceeds the conventional three-step prediction. A trajectory model including the induced Hartree field and spatially nonlocal recombination captures the cutoff trends with cluster size, wavelength, and intensity. 
The model predicts that changes in the driving conditions, such as a shorter wavelength or a lower peak intensity, can shift the maximum-energy recombination position from the opposite surface into the cluster interior.
These findings support a finite-size recollision picture of high-harmonic generation in dielectric nanoclusters and establish cluster size and driving-laser parameters as key factors governing the HHG cutoff.

\begin{acknowledgments}
This research was supported by MEXT Quantum Leap Flagship Program (MEXT Q-LEAP) under Grant No. JPMXS0118067246, MEXT Next-Generation Computational Science Global Reach $\&$ Innovation Program (GRIP) under Grant No. JPMXP1920260201, JSPS KAKENHI Grant Numbers JP24H00427, JP24K01224, JP24K23024, JP25K17367, JP25H00704 and JST SPRING, Grant Number JPMJSP2108. This work was also partially supported by JST K Program Grant Number JPMJKP24M1, Japan and the RIKEN TRIP initiative (HIKARI-COOL Tokyo). S.~Li acknowledges support from WINGS-QSTEP Program and the Special Graduate Program in Resilience Engineering (Nuclear Engineering and Management Course), the University of Tokyo. The numerical calculations are carried out using the computer facilities of Wisteria at the University of Tokyo (Project ID No.~go73). 

The authors declare no competing financial interest.
\end{acknowledgments}

\appendix

\section{Numerical setup and structure optimization}
\label{app:numerical_setup}

The atomic structures are optimized using the OpenMX package~\cite{Ozaki2003OpenMX,OzakiKino2004,OzakiKino2005}.

For the HHG calculations discussed in the main text, the three nanoclusters are placed at the center of a $6.4 \times 6.4 \times 8.0~\mathrm{nm}^3$ orthogonal simulation cell. The cell is discretized by a $192 \times 192 \times 340$ real-space grid, corresponding to grid spacings of approximately $0.033~\mathrm{nm}$ in the $x$ and $y$ directions and $0.024~\mathrm{nm}$ in the $z$ direction. The SiH$_4$ reference instead uses a $6.4\times6.4\times12.8~\mathrm{nm}^3$ cell with a $200\times200\times400$ grid. The time step is $1.0\times10^{-3}~\mathrm{fs}$ ($0.04134$ a.u.). For the reference calculations at 1600~nm, the propagation comprises 40000 time steps, corresponding to a total propagation time of 40~fs. Unless otherwise stated, the driving pulse is defined by Eq.~(\ref{eq:laser_vector_potential}) with envelope length parameter $\tau=32.04$~fs, photon energy $0.775$~eV, peak intensity $1.0\times10^{13}~\mathrm{W/cm^2}$, and polarization along the $z$ direction.

For the wavelength scan in Fig.~\ref{fig:wavelength_dependence}, the envelope length parameter is $\tau=16.02$, $24.03$, $32.04$, and $40.05~\mathrm{fs}$ at wavelengths of 800, 1200, 1600, and 2000~nm, respectively. Thus, the full pulse envelope spans approximately six optical cycles at each wavelength, $\tau\omega/(2\pi)\approx6$.

Norm-conserving pseudopotentials in the rps format from the SALMON pseudopotential library are used for both Si and H with local angular-momentum channels \(\mathrm{lloc}_{\mathrm{Si}}=2\) and \(\mathrm{lloc}_{\mathrm H}=0\). The exchange--correlation functional is the Perdew--Zunger LDA, consistent with the real-time TDDFT calculations described in the main text.

\begin{figure}[t]
\centering
\includegraphics[width=0.95\linewidth]{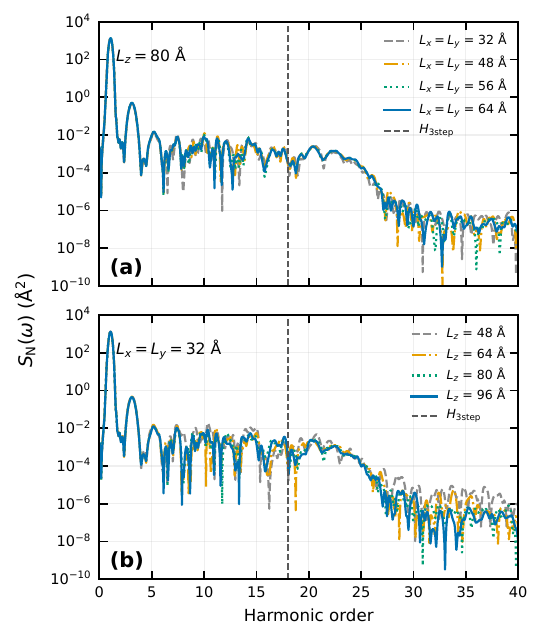}
\caption{
Box-size convergence of the HHG spectrum for Si$_{29}$H$_{36}$.
Panel (a) compares spectra obtained with different transverse box sizes \(L_x=L_y\) at fixed \(L_z=80~\text{\AA}\).
Panel (b) compares spectra obtained with different box lengths \(L_z\) along the laser-polarization direction at fixed \(L_x=L_y=32~\text{\AA}\).
These box-size tests are performed without a complex absorbing potential.
Both panels show the per-cluster spectrum $S_{\mathrm N}(\omega)$ on the same scale. The vertical dashed line marks \(H_{\mathrm{3step}}\).
}
\label{fig:box_convergence}
\end{figure}

A complex absorbing potential (CAP)~\cite{Otobe2004PRA} is applied near the two $z$ boundaries to suppress artificial reflections and wave-packet wraparound during real-time propagation. The absorbing term is added to the time-dependent Kohn--Sham Hamiltonian as
\begin{equation}
\hat{H}_{\mathrm{CAP}}(z)
=
-iW_{\mathrm{CAP}}(z),
\end{equation}
with
\begin{equation}
W_{\mathrm{CAP}}(z)
=
W_0
\max\left[
0,
\frac{|z|-(L_z/2-d_{\mathrm{CAP}})}
{d_{\mathrm{CAP}}}
\right].
\end{equation}
Here $L_z=8.0~\mathrm{nm}$ is the box length along the laser-polarization direction. For the three nanoclusters with a CAP, the absorbing layer thickness is $d_{\mathrm{CAP}}=1.6~\mathrm{nm}$ on each side and the maximum absorbing strength at the boundary is $W_0=10~\mathrm{eV}$. Thus, the absorber starts at $|z|=2.4~\mathrm{nm}$ and increases linearly up to the cell boundary at $|z|=4.0~\mathrm{nm}$. No absorbing potential is applied in the $x$ and $y$ directions for these calculations. For SiH$_4$, the absorber thicknesses are $(0.8,0.8,1.8)$~nm along $(x,y,z)$, with corresponding maximum strengths of $(5,5,10)$~eV. The Hartree/XC separation in Fig.~\ref{fig:hartree_xc} and the box-size tests in Fig.~\ref{fig:box_convergence} use no CAP.

The absorbed-electron fraction is of order \(10^{-3}\) under the main laser condition. The absorber therefore primarily suppresses boundary reflections rather than producing substantial ionization loss.

\begin{figure}[t]
\centering
\includegraphics[width=0.95\linewidth]{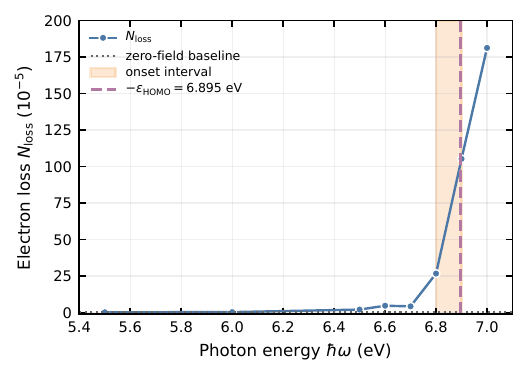}
\caption{
Photoionization-threshold check for Si$_{10}$H$_{16}$.
The escaped-electron number \(N_{\rm loss}\) after weak-field linear-response excitation is plotted as a function of photon energy.
The dotted horizontal line shows the zero-field baseline, the shaded region marks the pronounced onset of electron escape, and the dashed vertical line indicates the Koopmans-like estimate \(-\varepsilon_{\rm HOMO}=6.895~\mathrm{eV}\).
}
\label{fig:ip_check}
\end{figure}

Since the conventional three-step cutoff and the trajectory models use an ionization threshold as an input, we checked the relation between the Koopmans-like estimate \(I_{\rm p}\simeq-\varepsilon_{\rm HOMO}\) \citep{Mauger2019StructDyn} and the electron-escape threshold obtained in the same finite-system TDDFT setup. The relevant threshold for the present trajectory analysis is the energy required to eject an electron from the cluster into continuum-like states represented by the simulation box and absorber, rather than an adiabatic ionic relaxation energy. Figure~\ref{fig:ip_check} shows the escaped-electron number \(N_{\rm loss}\) after weak-field linear-response excitation as a function of photon energy for Si$_{10}$H$_{16}$. The zero-field baseline remains negligible below the threshold region, while \(N_{\rm loss}\) increases rapidly around \(6.8\)--\(6.9~\mathrm{eV}\). This onset coincides, within the photon-energy resolution of the scan, with \(-\varepsilon_{\rm HOMO}=6.895~\mathrm{eV}\). Thus, although \(-\varepsilon_{\rm HOMO}\) is a Koopmans-like estimate rather than a total-energy \(\Delta\)SCF ionization potential, it provides a reasonable numerical estimate of the photoemission threshold relevant to the present real-time TDDFT and absorber setup.

Real-space grid convergence is checked independently by varying the grid spacing at fixed simulation-cell dimensions. Box-size convergence is examined separately by varying the transverse and longitudinal cell dimensions at fixed grid spacings. Figure~\ref{fig:box_convergence} presents the latter tests, performed without a CAP.

\section{Analytical model of the induced Hartree field}
\label{app:dielectric_sphere}

We derive the analytical induced Hartree potential used to model the finite-size polarization field of the nanocluster. Since the laser wavelength is much larger than the cluster diameter, the external laser field can be treated as spatially uniform over the cluster. We therefore approximate the nanocluster as a dielectric sphere with radius $R_{\mathrm s}$ and dielectric constant $\varepsilon_{\mathrm s}$ embedded in vacuum.

Let $\mathbf u=\mathbf r-\mathbf r_{\mathrm c}$ be the position vector measured from the cluster center, with $u_z=z-z_{\mathrm c}$ denoting its component along the laser-polarization direction. For an external field $E_{\mathrm{ext}}(t)$ along the $z$ direction, the electrostatic potential satisfies Laplace's equation inside and outside the sphere. The interior ($|\mathbf u|\le R_{\mathrm s}$) and exterior ($|\mathbf u|>R_{\mathrm s}$) solutions are
\begin{align}
\phi_{\mathrm{in}}(\mathbf r,t)
&=
-\frac{3}{\varepsilon_{\mathrm s}+2}
E_{\mathrm{ext}}(t) u_z,
\\
\phi_{\mathrm{out}}(\mathbf r,t)
&=
-E_{\mathrm{ext}}(t)u_z
+
\frac{\varepsilon_{\mathrm s}-1}
{\varepsilon_{\mathrm s}+2}
E_{\mathrm{ext}}(t)
\frac{R_{\mathrm s}^{3}u_z}{|\mathbf u|^{3}}.
\end{align}
These expressions are obtained by imposing continuity of the electrostatic potential and of the normal component of the displacement field at $|\mathbf u|=R_{\mathrm s}$.

In this classical screening model, the induced electrostatic potential is obtained by subtracting the external potential,
$\phi_{\mathrm{ext}}=-E_{\mathrm{ext}}(t)u_z$.
With $\beta$ defined in Eq.~(\ref{eq:beta}), we obtain
\begin{equation}
\Delta\phi_{\mathrm H}^{\mathrm{model}}(\mathbf r,t)
=
\beta E_{\mathrm{ext}}(t)
\begin{cases}
u_z, & |\mathbf u| \le R_{\mathrm s}, \\[6pt]
\dfrac{R_{\mathrm s}^{3}u_z}{|\mathbf u|^{3}},
& |\mathbf u|>R_{\mathrm s},
\end{cases}
\end{equation}
In the Kohn--Sham Hamiltonian, we use the corresponding Hartree potential-energy correction for an electron,
\begin{equation}
\Delta V_{\mathrm H}^{\mathrm{model}}(\mathbf r,t)
=
-e\Delta\phi_{\mathrm H}^{\mathrm{model}}(\mathbf r,t).
\end{equation}
Using Eq.~(\ref{eq:hartree_field_model}), the induced field inside the sphere is
\begin{equation}
\Delta\mathbf E_{\mathrm H}^{\mathrm{model}}(\mathbf r,t)
=
-\beta E_{\mathrm{ext}}(t)\hat{\mathbf z},
\qquad
|\mathbf u|\le R_{\mathrm s},
\end{equation}
where \(\hat{\mathbf z}\) is the unit vector along the laser-polarization direction. This field opposes the external field and therefore describes dielectric screening. Outside the sphere ($|\mathbf u|>R_{\mathrm s}$), its $z$ component is
\begin{equation}
\Delta E_{\mathrm H,z}^{\mathrm{model}}(\mathbf r,t)
=
-\beta E_{\mathrm{ext}}(t)R_{\mathrm s}^{3}
\left[
\frac{1}{|\mathbf u|^{3}}
-
\frac{3u_z^2}{|\mathbf u|^{5}}
\right].
\end{equation}
This outside field decays as $1/|\mathbf u|^3$ and changes sign near the two poles of the sphere, producing the local field enhancement observed in the TDDFT induced Hartree field.

To determine the Si$_{29}$H$_{36}$ reference radius, we fit the three-dimensional TDDFT field snapshot underlying Fig.~\ref{fig:hartree_field}. Let $r=|\mathbf u|$ and let $\theta$ be the angle from the polarization axis. We fit the normalized field $\Delta E_{\mathrm H,z}/E_{\mathrm{ext},z}$ to a constant $-b$ in the interior ($r\le 3$~\AA) and to $C(3\cos^2\theta-1)/r^3$ in the exterior ($8\le r\le 12$~\AA). The dielectric-sphere solution gives $C=bR_{\mathrm s}^3$, so the fitted amplitudes determine the radius as $R_{\mathrm s}=(C/b)^{1/3}$.

\section{Intensity dependence of the cutoff prediction}
\label{app:intensity_dependence}

\begin{figure}[!htb]
\centering
\includegraphics[width=\linewidth]{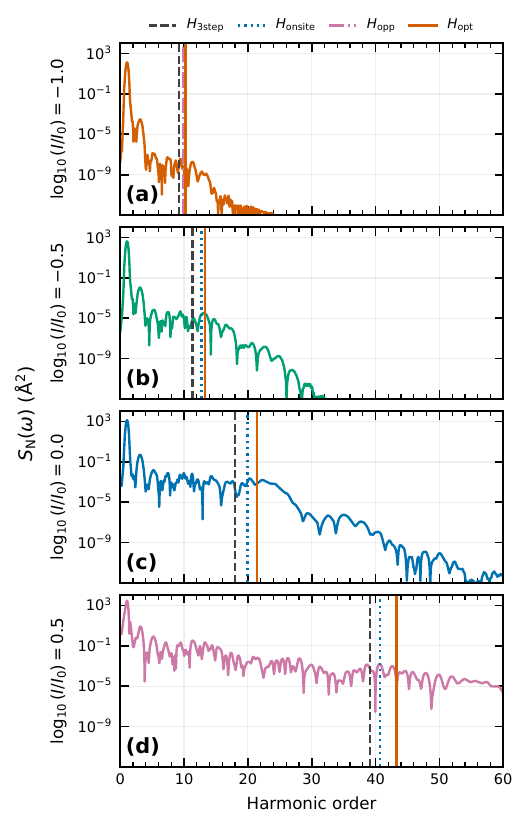}
\caption{
Intensity dependence of the HHG cutoff in Si$_{29}$H$_{36}$ at a wavelength of 1600~nm.
Panels (a)--(d) show TDDFT spectra calculated at different peak laser intensities, labeled by $\log_{10}(I/I_0)$ with $I_0=10^{13}~\mathrm{W/cm^2}$.
The vertical dashed, dotted, dash-dotted, and solid lines indicate $H_{\mathrm{3step}}$, $H_{\mathrm{onsite}}$, $H_{\mathrm{opp}}$, and $H_{\mathrm{opt}}$, respectively.
Table~\ref{tab:scan_cutoffs} lists the predicted cutoff orders and optimized recombination displacements.
}
\label{fig:intensity_dependence}
\end{figure}

Figure~\ref{fig:intensity_dependence} compares the TDDFT spectra and trajectory-model cutoff predictions for Si$_{29}$H$_{36}$ at different peak intensities and a fixed wavelength of 1600~nm. The maximum-energy trajectory ends inside the cluster at the two lowest intensities and reaches the opposite surface at the two highest.

At the highest intensity considered, the HHG spectrum develops a less sharply defined cutoff and a broad high-order tail, indicating dynamics beyond a simple well-defined recollision picture. The spectrum resembles the behavior observed when the self-consistent screening response is insufficient to maintain a clear plateau and cutoff structure (Fig.~\ref{fig:hartree_xc}). This similarity is consistent with an increasing role of ionization and electron emission, although the spectrum alone does not isolate their contributions.

\begin{table}[htbp]
\centering
\caption{Model cutoff orders for the wavelength, size, and intensity scans in Figs.~\ref{fig:wavelength_dependence}, \ref{fig:hhg_size}, and \ref{fig:intensity_dependence}. The common reference condition (Si$_{29}$H$_{36}$, 1600~nm, $I=I_0$) is listed once. Here $I_0=10^{13}~\mathrm{W/cm^2}$ and $D=|z_{\mathrm r}-z_{\mathrm i}|/(2R_{\mathrm s})$ is the optimized recombination displacement in units of the cluster diameter.}
\label{tab:scan_cutoffs}
\setlength{\tabcolsep}{2pt}
\begin{tabular}{@{}lrrrrrrr@{}}
\hline
System & $\lambda$ (nm) & $\log_{10}(I/I_0)$ & $H_{\mathrm{3step}}$ & $H_{\mathrm{onsite}}$ & $H_{\mathrm{opp}}$ & $H_{\mathrm{opt}}$ & $D$ \\
\hline
Si$_{29}$H$_{36}$ & 800  & 0.0 & 5.33 & 6.56 & 6.11 & 6.81 & 0.36 \\
Si$_{29}$H$_{36}$ & 1200 & 0.0 & 10.29 & 12.18 & 12.87 & 12.95 & 0.77 \\
Si$_{29}$H$_{36}$ & 1600 & 0.0 & 18.00 & 19.95 & 21.38 & 21.38 & 1.00 \\
Si$_{29}$H$_{36}$ & 2000 & 0.0 & 29.38 & 30.80 & 32.67 & 32.67 & 1.00 \\
\hline
SiH$_4$           & 1600 & 0.0 & 20.79 & 20.58 & 21.43 & 21.43 & 1.00 \\
Si$_{10}$H$_{16}$ & 1600 & 0.0 & 18.67 & 19.65 & 20.73 & 20.73 & 1.00 \\
Si$_{59}$H$_{60}$ & 1600 & 0.0 & 17.60 & 20.62 & 22.03 & 22.03 & 1.00 \\
\hline
Si$_{29}$H$_{36}$ & 1600 & $-1.0$ & 9.20 & 10.01 & 9.92 & 10.20 & 0.46 \\
Si$_{29}$H$_{36}$ & 1600 & $-0.5$ & 11.31 & 12.73 & 13.25 & 13.30 & 0.77 \\
Si$_{29}$H$_{36}$ & 1600 & 0.5 & 39.13 & 40.65 & 43.30 & 43.30 & 1.00 \\
\hline
\end{tabular}
\end{table}

\end{document}